\documentclass[runningheads]{llncs}

\usepackage[T1]{fontenc}
\usepackage{graphicx}
\usepackage{amsmath}
\usepackage{amssymb}
\usepackage{booktabs}
\usepackage{multirow}
\usepackage{tabularx}
\usepackage{float}
\usepackage{placeins}
\usepackage{xcolor}
\usepackage{marvosym}

\newcommand{\methodname}{DIVO-Factors}
\newcommand{\rankic}{RankIC}
\begin{document}

\title{Lifecycle-Aware Management of Algorithmically Discovered Quantitative Factors}
\titlerunning{Lifecycle-Aware Factor Management}

\author{Muyao Zhong\inst{1,3} \and Peng Yang\inst{2,3}\textsuperscript{\Letter}}
\authorrunning{M. Zhong and P. Yang}
\institute{Department of Electronic Information, Harbin Institute of Technology,
Harbin 150001, China
\and
Department of Statistics and Data Science, Southern University of Science and
Technology (SUSTech), Shenzhen 518055, China
\and
Guangdong Provincial Key Laboratory of Brain-Inspired Intelligent Computation,
Department of Computer Science and Engineering, SUSTech, Shenzhen 518055, China\\
\email{12149032@mail.sustech.edu.cn, yangp@sustech.edu.cn}}

\maketitle
\begingroup
\renewcommand{\thefootnote}{\Letter}
\footnotetext{Corresponding author: Peng Yang}
\endgroup

\begin{abstract}
Artificial intelligence assisted factor discovery can generate quantitative factors at a scale that makes post discovery management difficult.
When only the selected signal and validation score are retained, later users have limited evidence for judging whether a factor is trustworthy, reproducible, applicable to a target universe, or already decaying.
To address this problem, we treat a selected factor as a managed record that preserves birth context, action provenance, evaluator evidence, post discovery behavior, and semantic audit replay status.
We present \methodname{}, a runtime layer that wraps upstream discovery engines and converts their outputs into managed factor records.
On Chinese A share factor search workloads, \methodname{} is compared with seed-pool selection, random template search, typed genetic programming, and an AlphaBench-guided evolutionary algorithm.
The experiments show that algorithmically discovered factors can remain traceable after selection when they are linked to context, evidence logs, lifecycle signals, and replay checks under a shared evaluator protocol.
These results position lifecycle-aware factor management as an audit and governance layer for artificial intelligence assisted discovery.

\end{abstract}

\section{Introduction}
\label{sec:introduction}

Quantitative factor research has long used human designed signals to connect market data with expected returns and risk in asset pricing~\cite{famafrench1993} and with trading opportunities in formulaic alpha research~\cite{kakushadze2016formulaic}.
Classical examples include value and size factors in asset pricing models~\cite{famafrench1993}, momentum signals based on past returns~\cite{jegadeesh1993momentum}, and liquidity measures based on trading frictions~\cite{amihud2002illiquidity}.
These factors still require validation and monitoring, yet their economic hypotheses and simple forms provide semantic anchors for later review.
For example, a book to market ratio suggests a value hypothesis~\cite{famafrench1993}, and a past return signal suggests a momentum hypothesis~\cite{jegadeesh1993momentum}.
This historical setting made factor management partly reliant on human interpretation of the signal form and the economic story behind it.

Algorithmically discovered factors change this management assumption.
Formulaic alpha libraries~\cite{kakushadze2016formulaic} show how programmatic expressions can define large signal spaces.
AutoAlpha~\cite{autoalpha2020} uses evolutionary algorithm (EA) search to scale candidate generation, and Warm-start genetic programming (GP)~\cite{warmstartgp2024} uses initialization and structural constraints.
Reinforcement learning (RL) based alpha collection~\cite{rlalphacollection2023} learns factor construction policies.
AlphaBench~\cite{alphabench2026} studies large language model (LLM) generation, evaluation, and search tasks for factor mining.
Together, these routes can generate many candidate signals at a scale that human researchers cannot inspect one by one.
The algorithmic examples A1 and A2 in Table~\ref{tab:factor_examples} show how mined signals can combine nested ranking, moving averages, price changes, z-scores, and traded amount transforms.
Such expressions can obtain strong validation scores while offering limited direct evidence about the market condition, stock universe, or time period in which they should remain valid.
The safety issue therefore extends beyond whether automated search can find high scoring factors, since repeated testing can inflate false discoveries~\cite{harvey2016crosssection} and a growing factor pool raises redundancy and selection concerns~\cite{feng2020factorzoo}.
It also concerns whether the evidence behind an algorithmically discovered factor remains available for inspection~\cite{hubble2026}, whether the factor applies to the intended universe and period as factor payoffs change over time~\cite{neuhierl2024timing}, and whether later degradation can be reviewed~\cite{falck2021decay}.

\begin{table}[!t]
\centering
\caption{Illustrative factor examples. The row identifiers H1, H2, A1, and A2 are used for textual reference. Inputs include accounting variables, returns, close price, traded amount, and dollar volume. Operators include ratios, absolute value, rank, z-score, moving average, exponential moving average, price change, and linear decay. The algorithmic rows are formulas observed in the experiment audit records.}
\label{tab:factor_examples}
\footnotesize
\setlength{\tabcolsep}{4pt}
\renewcommand{\arraystretch}{1.08}
\begin{tabularx}{\textwidth}{>{\raggedright\arraybackslash}p{0.16\textwidth}>{\raggedright\arraybackslash}X}
\toprule
Source & Expression \\
\midrule
Human H1 & \parbox[t]{\linewidth}{\raggedright\footnotesize\ttfamily book\_to\_market = book\_equity / market\_equity \normalfont\cite{famafrench1993}.} \\
Human H2 & \parbox[t]{\linewidth}{\raggedright\footnotesize\ttfamily illiquidity = abs(return) / dollar\_volume \normalfont\cite{amihud2002illiquidity}.} \\
Algorithm A1 &
\parbox[t]{\linewidth}{\raggedright\footnotesize\ttfamily
sma(0.5 * rank(rank(close / sma(close, 60) - 1))\\
\quad + 0.5 * rank(rank(delta(close, 5))), 3)\\
\quad * rank(zscore(rank(amount)))} \\
Algorithm A2 &
\parbox[t]{\linewidth}{\raggedright\footnotesize\ttfamily
zscore(rank(decay\_linear(rank(rank(delta(close, 5)))\\
\quad + rank(ema(rank(amount), 20)), 60))\\
\quad + rank(0.5 * rank(rank(delta(close, 5)))\\
\quad + 0.5 * rank(ema(rank(amount), 20))))} \\
\bottomrule
\end{tabularx}
\end{table}

These heterogeneous routes can be compared through the evaluation step, where a candidate factor is scored on market data.
Let \(f\) denote a factor construction rule, model, or program that maps market data to a market signal.
Given a market dataset \(D\), an evaluator returns a record \(\mathcal{Q}_D(f)\).
Formulaic alpha~\cite{kakushadze2016formulaic} evaluation records include predictive and implementation diagnostics.
AlphaBench~\cite{alphabench2026} uses related records for generation, evaluation, and search tasks in factor mining.
The predictive part may include information coefficient (IC) and Rank Information Coefficient (\rankic{}), which are correlation based factor diagnostics in formulaic alpha evaluation~\cite{kakushadze2016formulaic}.
The implementation part may include turnover, coverage, risk, validity, and evaluator metadata used by benchmarked factor-mining protocols such as AlphaBench~\cite{alphabench2026}.
Discovery frameworks differ in candidate generation.
After candidates are produced, the selection step can be abstracted as
\[
    f^\star=\operatorname{select}\left(\{(f_i,\mathcal{Q}_D(f_i))\}_{i=1}^{n}\right).
\]
This compact abstraction explains why many methods can be compared under a shared evaluator, but it also hides the information needed to manage the selected factor after the score is reported.

The next question is what remains attached to \(f^\star\) after selection.
This question becomes sharper in LLM based factor discovery, where search can include research interaction as well as candidate generation.
Alpha-GPT~\cite{alphagpt2025} introduced human and artificial intelligence interactive proposal, AlphaBench~\cite{alphabench2026} benchmarked generation, evaluation, and search tasks, and AlphaAgent~\cite{alphaagent2025} regularized originality and complexity.
FactorMiner~\cite{factorminer2026} reused skills and experience memory, QuantaAlpha~\cite{quantaalpha2026} evolved complete mining trajectories, and Hubble~\cite{hubble2026} emphasized safe and reproducible LLM guided discovery.
These systems show that artificial intelligence assisted factor discovery can produce and evaluate candidates effectively.
The remaining lifecycle task is to link the selected factor to its birth dataset, evaluation protocol, action evidence, and post discovery curves so that later users can inspect provenance, applicable scope, and decay before portfolio deployment.

Three well documented risks make this evidence necessary.
Repeated testing can produce false discoveries~\cite{harvey2016crosssection}, redundancy complicates factor libraries~\cite{feng2020factorzoo}, and strategy decay after discovery or publication appears in systematic strategy studies~\cite{falck2021decay} and anomaly timing research~\cite{neuhierl2024timing}.
When a mined factor lacks lifecycle evidence, later users have limited grounds for deciding where the factor applies, whether its signal has weakened, and whether it should remain active, enter review, or be retired.
The contribution needed at this stage is therefore a lifecycle-aware and auditable management layer around factor discovery.

\begin{figure}[!t]
    \centering
    \includegraphics[width=0.98\textwidth]{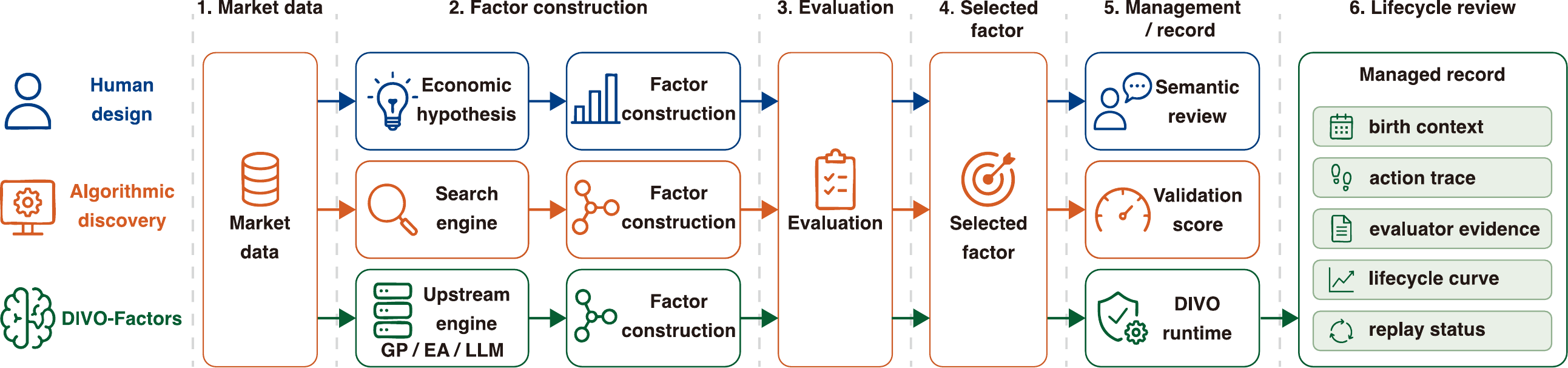}
    \caption{Unified view of factor discovery and factor management. All approaches construct and evaluate candidate factors, but ordinary algorithmic discovery often stops at a selected signal and validation score, while \methodname{} wraps upstream engines with a runtime that preserves context, action trace, evaluator evidence, lifecycle curve, and replay status for lifecycle review.}
    \label{fig:comparison}
\end{figure}

This paper presents \methodname{} for lifecycle-aware management of algorithmically discovered factors.
The name DIVO is used as a system codename.
\methodname{} can wrap different upstream discovery engines, including template search, GP, EA, and LLM based proposal.
It records each research step as a typed action and binds the selected factor to its birth dataset, evaluator evidence, action provenance, structured memory, lifecycle curve, and semantic audit replay status.
Figure~\ref{fig:comparison} illustrates the shift from a factor and score output to a managed factor record.

The central claim concerns lifecycle-aware, traceable, and auditable management of algorithmically discovered quantitative factors.
Selected factors should remain connected to their birth context, action provenance, evidence trail, lifecycle curve, and semantic audit replay contract so that later users can inspect the research record and review whether the factor still belongs in a managed factor library.
The paper makes two contributions.
\begin{itemize}
    \item We formulate lifecycle-aware factor management for algorithmically discovered quantitative factors, where a selected factor is paired with context, evidence, lifecycle, and audit replay information for later inspection and review.
    \item We present \methodname{} as a runtime layer that can wrap different factor discovery engines and convert their outputs into managed factor records with typed actions, evaluator evidence, structured memory, lifecycle monitoring, and semantic audit replay.
\end{itemize}

\section{Related Work}
\label{sec:related_work}

Human designed factors provide the historical reference point for factor management.
Asset pricing studies introduce value and size factors through observable accounting variables~\cite{famafrench1993}.
Momentum studies use past return behavior~\cite{jegadeesh1993momentum}.
Liquidity factors use trading frictions~\cite{amihud2002illiquidity}.
This tradition does not remove the need for false discovery control~\cite{harvey2016crosssection}, factor redundancy analysis~\cite{feng2020factorzoo}, or decay monitoring after publication~\cite{falck2021decay}.
It does provide a semantic starting point for later review because the factor form usually indicates why the signal might work and where it might fail.
Algorithmically discovered factors weaken this starting point when search operators produce expressions whose economic meaning is difficult to infer from syntax alone.

Automated factor discovery has focused on expanding and searching the candidate space.
AutoAlpha~\cite{autoalpha2020} represents a hierarchical evolutionary route, Warm-start GP~\cite{warmstartgp2024} improves genetic programming through initialization and structural constraints, and AlphaPROBE~\cite{alphaprobe2026} adds retrieval-guided evolution over a factor pool.
RL based alpha collection~\cite{rlalphacollection2023} instead learns policies for constructing complementary factor expressions.
QuantFactor REINFORCE~\cite{quantfactorreinforce2025} reduces policy-gradient variance and rewards steadier factors, while Learning from Expert Factors~\cite{expertfactors2025} uses expert-factor subsequences for trajectory-level reward shaping.
These methods are central to scalable factor generation because they produce many candidates and rank them through evaluator diagnostics.
Their usual research object is the generated factor together with its evaluation score.

LLM based factor discovery expands the same evaluator driven search into an interactive research process.
TreEvo~\cite{treevo2025v1} extends evolutionary search by representing LLM thoughts as hierarchical trees and applying structure-aware operators.
Alpha-GPT~\cite{alphagpt2025} introduces human and artificial intelligence interactive proposal, AlphaBench~\cite{alphabench2026} defines benchmark tasks for generation, evaluation, and search, and AlphaAgent~\cite{alphaagent2025} regularizes proposal behavior through originality, hypothesis alignment, and complexity control.
Longer loops add memory, trajectory organization, and safer execution.
FactorMiner~\cite{factorminer2026} incorporates modular skills and experience memory, QuantaAlpha~\cite{quantaalpha2026} evolves complete mining trajectories, and Hubble~\cite{hubble2026} constrains generation through an operator language, execution sandbox, deterministic pipeline, and diagnostic records.
These frameworks show that AI can participate in factor discovery through proposal, evaluation, memory, and safety mechanisms.

General machine learning lifecycle systems address adjacent requirements by recording models, pipelines, configurations, metrics, and experiment metadata and by organizing training, deployment, monitoring, and artifact lineage~\cite{kreuzberger2023mlops}.
Such infrastructure can store and orchestrate \methodname{} records, while the factor-specific schema adds birth context, evaluator diagnostics, action provenance, and post discovery lifecycle curves.

\begin{table}[t]
\centering
\caption{Management and safety features in representative automated factor discovery frameworks.}
\label{tab:related_work_checklist}
\scriptsize
\setlength{\tabcolsep}{3.2pt}
\renewcommand{\arraystretch}{1.06}
\resizebox{\textwidth}{!}{%
\begin{tabular}{lccccc}
\toprule
Framework & Search & Memory or trajectory & Safe execution & Evidence chain & Lifecycle \\
\midrule
AutoAlpha~\cite{autoalpha2020} & \(\checkmark\) &  &  &  &  \\
Warm-start GP~\cite{warmstartgp2024} & \(\checkmark\) &  &  &  &  \\
AlphaBench~\cite{alphabench2026} & \(\checkmark\) &  &  &  &  \\
AlphaAgent~\cite{alphaagent2025} & \(\checkmark\) &  &  &  &  \\
FactorMiner~\cite{factorminer2026} & \(\checkmark\) & \(\checkmark\) &  &  &  \\
QuantaAlpha~\cite{quantaalpha2026} & \(\checkmark\) & \(\checkmark\) &  &  &  \\
Hubble~\cite{hubble2026} & \(\checkmark\) &  & \(\checkmark\) & \(\checkmark\) &  \\
\methodname{} & \(\checkmark\) & \(\checkmark\) & \(\checkmark\) & \(\checkmark\) & \(\checkmark\) \\
\bottomrule
\end{tabular}%
}
\end{table}

Table~\ref{tab:related_work_checklist} summarizes how representative automated discovery frameworks expose lifecycle management and auditability features.
The comparison is not a factor quality ranking.
It shows that prior work covers search, memory, trajectory organization, safe execution, and partial evidence recording, while lifecycle review and action record evidence binding remain less central.
The runtime studied here treats these properties as the managed record of a selected factor, which motivates the system design in the next section.

\section{Methodology}
\label{sec:methodology}

\begin{figure}[!t]
    \centering
    \includegraphics[width=0.98\textwidth]{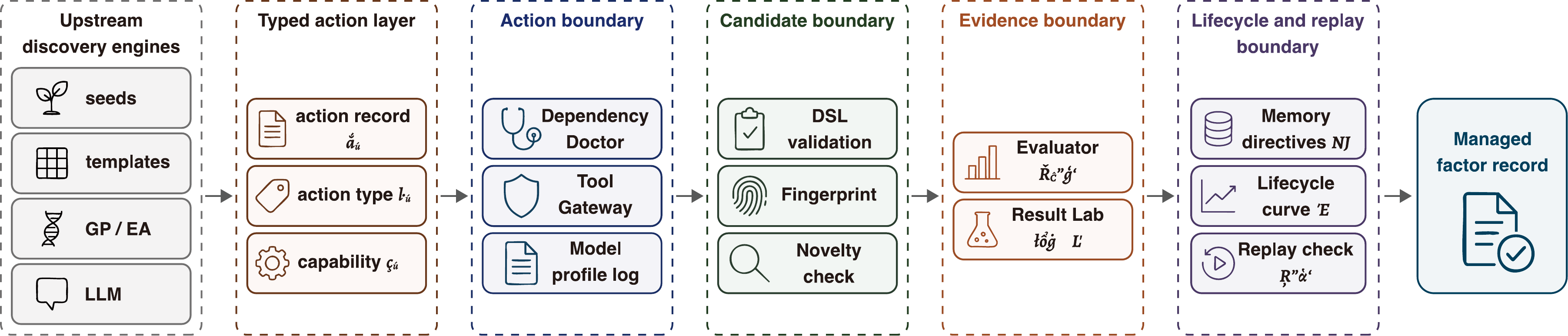}
    \caption{\methodname{} runtime contract flow. Upstream discovery engines are normalized into typed action records, passed through action, candidate, evidence, and lifecycle audit boundaries, and accumulated as retained evidence from which a managed factor record can be constructed and inspected.}
    \label{fig:method_runtime}
\end{figure}

\methodname{} is a management runtime around upstream factor discovery engines.
An upstream engine may be a fixed seed selector, template sampler, GP system, EA system, RL policy, or LLM based proposal loop.
The runtime requirement is the same across these generators.
A selected factor must expose the event that produced it, the authorization and candidate state used during evaluation, and the evaluator context that produced its score.
The record must also preserve how evidence affected memory, how post discovery behavior changed, and whether the retained timeline passes an audit consistency check.
The runtime therefore separates four boundaries, as shown in Figure~\ref{fig:method_runtime}.
The action boundary governs service use, the candidate boundary governs factor validity and novelty, the evidence boundary binds scores to data and evaluator context, and the lifecycle audit boundary turns retained evidence into later review and inspection.

The implementation realizes these boundaries through a small set of runtime mechanisms.
The typed action layer normalizes an upstream discovery event or research intent into an action record with an action type and requested capability.
The Dependency Doctor checks required capabilities before search begins, while the Tool Gateway authorizes evaluator calls, factor tools, persistence, and model endpoints during the run.
For model based proposals, the model profile log records model profile, prompt hash, tool payload, and response excerpts as action artifacts.
The validator and fingerprint service reject invalid or duplicate candidate states before evaluation.
The evaluator returns \(\mathcal{Q}_D(f)\), and the Result Lab evidence store links actions, candidate states, metric records, artifacts, memory writes, and audit events.
The memory store converts retained evidence into directives, the lifecycle monitor constructs post discovery curves and review status, and the replay harness checks the semantic consistency of the stored timeline.

\subsection{Action Contract}

A managed factor discovery run is represented as an action trajectory \(\tau=(a_1,\ldots,a_T)\).
Each action is a typed runtime event
\[
    a_t=(r_t,k_t,c_t,x_t,y_t,\sigma_t,\rho_t,e_t),
\]
where \(r_t\) is the role identity, \(k_t\in\mathcal{K}\) is the action type, \(c_t\) is the requested capability, \(x_t\) and \(y_t\) are input and output artifacts, \(\sigma_t\) is the action status, \(\rho_t\) is a rejection reason when present, and \(e_t\) is the timeline event identifier.
The type set \(\mathcal{K}\) includes \textsc{Propose}, \textsc{Mutate}, \textsc{Crossover}, \textsc{Validate}, \textsc{Evaluate}, \textsc{Rank}, \textsc{Remember}, \textsc{Reject}, and \textsc{Replay}.
For a service action, authorization is checked by
\[
    \operatorname{auth}(a_t)=1
    \Longleftrightarrow c_t\in C \ \wedge\ \operatorname{perm}(r_t,c_t)=1 .
\]
Actions that fail authorization are blocked before they can update candidate ranking, memory, or persisted evidence.
Blocked actions still enter the log \(L\) with status \(\sigma_t\) and rejection reason \(\rho_t\).
These records make capability failures, permission failures, fallbacks, and completed service calls distinguishable after the run.

\subsection{Candidate and Evidence State}

A generated factor is represented as a stateful candidate object
\[
    z_t=(f_t,h(f_t),p_t,o_t,\sigma_t,\rho_t),
\]
where \(f_t\in\mathcal{F}\) is the candidate rule, \(h(f_t)\) is the canonical fingerprint, \(p_t\) records parent candidates, \(o_t\) records the generating operator, \(\sigma_t\) is the candidate status, and \(\rho_t\) is a rejection reason.
In the current implementation, \(f_t\) is an executable domain-specific language expression.
The validator checks syntax, operator support, field availability, and type compatibility.
After validation, \(h(f_t)\) is compared with earlier fingerprints \(H_{<t}\).
Duplicate candidates and directive-violating candidates are rejected before evaluation, and every rejection is appended to \(L\).

An accepted candidate becomes evidence through an evaluation request
\[
    q_t=(f_t,D,\eta_t,v_t,\kappa_t),
\]
where \(D\) is the universe and split profile, \(\eta_t\) contains evaluator settings, \(v_t\) identifies the evaluator version, and \(\kappa_t\) records cache or profile state when available.
The evaluator returns \(\mathcal{Q}_D(f_t)\).
The main factor diagnostics include Pearson IC, which measures cross-sectional linear association with forward returns, Spearman \rankic{}, which measures the corresponding rank association, and quantile-spread diagnostics, which compare forward returns across ranked factor buckets.
The experiment protocol in Section~\ref{sec:experiments} defines the reported variants of these diagnostics.
The Result Lab evidence store links action events, candidate states, metric records, artifacts, memory writes, and audit events through
\[
    a_t\rightarrow L,\qquad
    z_t\rightarrow L,\qquad
    \mathcal{Q}_D(f_t)\rightarrow L .
\]
This binding prevents a reported factor score from being separated from the factor, dataset, evaluator version, cache state, and action that produced it.

\subsection{Memory and Lifecycle Control}

\methodname{} converts logged evidence into structured memory directives
\[
    M=\operatorname{dir}(L),\qquad
    m_j=(\ell_j,\phi_j,s_j,u_j),
\]
where \(\ell_j\) is the directive type, \(\phi_j\) is the formula pattern or search condition, \(s_j\) is the evidence source, and \(u_j\) is the directive scope.
Directive types include prefer, avoid, risk, and constraint.
During generation, recalled directives bias proposal, mutation, and crossover.
During validation and ranking, relevant directives can block a candidate or adjust its governed score.
Every memory recall and memory write is logged, so later inspection can recover how prior evidence affected a later action.

The same evidence gives a selected factor a post selection record
\[
    b_t=(f_t,h(f_t),D_b,\tau,L,M,\Gamma_{b,T},\omega_t,R_{\mathrm{audit}}(\tau)),
\]
where \(D_b\) is the birth dataset and evaluation protocol, \(\Gamma_{b,T}\) is the metric curve observed after the birth cutoff, and \(\omega_t\) is the lifecycle status.
Here \(\Gamma_{b,T}\) contains rolling IC, rolling \rankic{}, directed quantile spread, quantile monotonicity, coverage, and turnover.
The status \(\omega_t\in\{\textsc{Active},\textsc{Watch},\textsc{Retired}\}\) is assigned from trailing evidence.
The lifecycle record is a management object that documents where the factor came from, how it behaved after discovery, and which evidence supports later revalidation.

\subsection{Audit Replay and Selection}

Semantic audit replay reconstructs a normalized event signature to verify the integrity of the retained action record.
The replay harness removes timestamps and request identifiers while retaining action type, capability, candidate fingerprint, status, rejection reason, evaluator profile, persisted metric keys, memory writes, event order, and replay signature.
The audit contract is
\[
    R_{\mathrm{audit}}(\tau)=1
    \Longleftrightarrow
    \operatorname{sig}(\tau,L)=\operatorname{sig}(\operatorname{replay}(\tau,L)).
\]
The check fails when a required event, event order, candidate fingerprint, status, evaluator key, or memory source is missing or changes.
This audit foundation can be extended toward computational reproduction by retaining executable data, code, environment, service, and random-state artifacts.

The evaluated implementation applies governance as hard admissibility filtering before financial ranking.
Invalid, duplicate, and directive-violating candidates are removed, and the remaining candidates are ordered by the declared diagnostic \(s(\mathcal{Q}_D(f_t))\).
This design makes the effect of governance on the candidate set and evidence trail explicit.

\section{Experiments}
\label{sec:experiments}

\subsection{Protocol}

The experiments evaluate two questions.
First, can algorithmically discovered factors from different upstream generators remain comparable under the same evaluator protocol.
Second, what management evidence and operational tradeoffs does the runtime add around those selected factors.
All main experiments use the China Securities Index 300 (CSI300) Chinese A share pool with at most 300 symbols.
The loaded data span January 1, 2016 to December 26, 2025.
Candidate search and selection use the 2021 validation year as the birth context, and the post discovery test window covers January 1, 2022 to December 26, 2025.
All search rows use horizon 5 and five quantiles.

Factor direction is fixed before test metrics are inspected.
For a selected factor \(f\), the direction is
\[
d(f)=
\begin{cases}
\mathrm{sign}(\rankic{}_{\mathrm{valid}}(f)), & \rankic{}_{\mathrm{valid}}(f)\ne 0,\\
\mathrm{sign}(\mathrm{IC}_{\mathrm{valid}}(f)), & \rankic{}_{\mathrm{valid}}(f)=0 .
\end{cases}
\]
Reported test IC and \rankic{} are multiplied by \(d(f)\).
This protocol treats a negative raw IC or \rankic{} as a reversible factor direction only when the direction is determined on validation data.

\subsection{Baselines and Runtime Variants}

The stochastic search budget is 120 candidate attempts per run, and each stochastic method uses ten seeds.
Accepted evaluator calls can be lower when governance blocks candidates before evaluation.
The fixed seed-pool selector chooses from 42 fixed formulas by validation absolute \rankic{} and serves as a sanity baseline within that fixed pool.
Random template search samples formula templates without a learning loop.
Native typed GP evolves typed symbolic formulas through mutation, crossover, and validation split fitness.
The AlphaBench-guided evolutionary algorithm baseline uses population selection, mutation, crossover, duplicate filtering, and validation absolute \rankic{} selection following the AlphaBench~\cite{alphabench2026} factor mining task framing.
These methods are treated as upstream discovery engines whose outputs can be evaluated under a shared protocol.

\methodname{} is evaluated through five runtime variants.
Search only keeps governed evaluator calls and duplicate filtering.
Role review adds soft role directives.
Memory soft adds structured memory recall.
Memory hard applies memory with directive rejection.
Integrated governance combines role review, memory preload, hard directives, duplicate filtering, audit logging, and replay evidence.
The ablation studies the governed runtime contract, while local model integration checks test compatibility and evidence logging through local open source LLM endpoints.

\subsection{Lifecycle and Context Checks}

Lifecycle analysis treats the 2021 validation profile as the factor birth context and the 2022 to 2025 window as the post discovery observation period.
Each lifecycle curve contains rolling IC, rolling \rankic{}, directed quantile spread, quantile monotonicity, coverage, and turnover.
A rule-based monitor assigns \textsc{Active}, \textsc{Watch}, or \textsc{Retired} from a 60-trading-day trailing window.
The default thresholds are coverage \(0.9\), quantile monotonicity \(0.5\), and turnover \(0.3\).
These values define one review policy fixed before post discovery inspection, and the resulting states guide later validation and review triage.
The policy can be calibrated on earlier observation periods according to the review costs and risk tolerance of a deployment.

Context robustness re-evaluates selected formulas on the full test window, two subperiods, the 2025 stress window, three fixed-seed random 150-stock subsets, three external stock pools, and two horizon shifts.
Formula direction remains fixed by validation data in every context.
Selected-factor provenance verification checks whether each \methodname{} factor can be linked to a run artifact, formula, fingerprint, action event, evaluator evidence, and memory or audit event.
Status sensitivity evaluates 81 lifecycle threshold settings.
Lifecycle gating assigns status from 2022 to 2024 evidence and evaluates the resulting groups in 2025.

\subsection{Metrics and Artifacts}
\label{sec:metrics_artifacts}

Let \(S_t\) be tradable symbols on date \(t\), \(x_{i,t}=d(f)f_{i,t}\) be the validation-directed factor value, \(r_{i,t+h}\) be the horizon-\(h\) forward return, and \(\mathcal{T}\) be the evaluation dates.
The daily predictive diagnostics are
\[
\begin{aligned}
\mathrm{IC}_t(f) &=
\operatorname{corr}_{i\in S_t}\!\left(x_{i,t}, r_{i,t+h}\right),\\
\rankic{}_t(f) &=
\operatorname{corr}_{i\in S_t}\!\left(\operatorname{rank}_i(x_{i,t}), \operatorname{rank}_i(r_{i,t+h})\right),\\
\operatorname{IR}_{R}(f) &=
\frac{\operatorname{mean}_{t\in\mathcal{T}}\rankic{}_t(f)}
{\operatorname{sd}_{t\in\mathcal{T}}\rankic{}_t(f)} ,
\end{aligned}
\]
where \(\operatorname{IR}_{R}\) is the \rankic{} information ratio.
For \(K\) quantiles, let \(G_{q,t}\) be the \(q\)-th quantile group and \(\bar r_{q,t}=|G_{q,t}|^{-1}\sum_{i\in G_{q,t}} r_{i,t+h}\).
The lifecycle diagnostics are
\[
\begin{aligned}
\operatorname{QSpread}_t(f) &= \bar r_{K,t}-\bar r_{1,t},\\
\operatorname{Mono}_t(f) &=
\frac{1}{K-1}\sum_{q=1}^{K-1}\mathbf{1}\!\left[\bar r_{q+1,t}\ge \bar r_{q,t}\right],\\
\operatorname{Cov}_t(f) &=
\frac{|\{i\in S_t:x_{i,t}\ \mathrm{is\ valid}\}|}{|S_t|},\\
\operatorname{Turn}_t(f) &=
\frac{1}{|S_t|}\sum_{i\in S_t}|p_{i,t}-p_{i,t-1}|,
\end{aligned}
\]
where \(p_{i,t}\) is the percentile rank of \(x_{i,t}\) among symbols on date \(t\).
Reported means are time averages over the relevant evaluation window.
For a set of re-evaluation contexts \(\mathcal{C}\), the positive-context count reported as Pos. is
\[
\operatorname{PosCtx}(f)=
\sum_{c\in\mathcal{C}}\mathbf{1}\!\left[
\operatorname{mean}_{t\in\mathcal{T}_c}\rankic{}_{t,c}(f)>0
\right]\big/|\mathcal{C}|.
\]
Governance diagnostics report blocked duplicate or directive-violating candidates, action trace coverage, managed record construction, lifecycle status construction, and replay evidence.
Under the shared evaluator, these predictive diagnostics provide comparable assessment across discovery methods and context shifts.

\section{Results}
\label{sec:results}

\subsection{Main Evidence Matrix}

Table~\ref{tab:search_effectiveness} separates factor diagnostics from managed record evidence.
Panel A shows that algorithmically discovered signals from different upstream generators remain evaluable under the same protocol, and \methodname{} selects 10 unique signals across 10 seeds.
Its directed test \rankic{} is \(0.0364\pm0.0058\), which is below the AlphaBench-guided evolutionary algorithm at \(0.0447\pm0.0048\) and close to the fixed seed pool selector and native typed GP.
This result demonstrates evaluator compatibility and search diversity under the shared protocol.
The strongest evolutionary baseline remains a stronger score optimizer in this setting, so the management claim is evaluated through Panel B.
Panel B evaluates whether each selected output carries the evidence required for subsequent lifecycle review.
For a downstream researcher, the record makes the source run, validation context, lifecycle trail, and runtime blocking evidence available before reuse or retesting.

\begin{table}[H]
\centering
\caption{Main experimental evidence. Arrows indicate the preferred direction. Time, Rand., Pools, and Hor. summarize time window, random pool, external pool, and horizon shift contexts. Lifecycle gives post hoc review labels, while Trace and Record require retained run evidence.}
\label{tab:search_effectiveness}
\scriptsize
\setlength{\tabcolsep}{3.0pt}
\renewcommand{\arraystretch}{1.08}
\resizebox{\textwidth}{!}{%
\begin{tabular}{lrrrrrr}
\toprule
\multicolumn{7}{c}{\textit{A. Discovery diagnostics under shared evaluator protocol}} \\
\midrule
Method & Test \(\uparrow\) & Time \(\uparrow\) & Rand. \(\uparrow\) & Pools \(\uparrow\) & Hor. \(\uparrow\) & Pos. \(\uparrow\) \\
\midrule
Fixed seed-pool & 0.0395 & $0.0249\pm0.0323$ & $0.0377\pm0.0005$ & $0.0777\pm0.0439$ & $0.0418\pm0.0090$ & 11/12 \\
Random templates & $0.0072\pm0.0002$ & $0.0132\pm0.0123$ & $0.0085\pm0.0039$ & $0.0306\pm0.0215$ & $0.0104\pm0.0063$ & 12/12 \\
Native typed GP & $0.0397\pm0.0008$ & $0.0251\pm0.0324$ & $0.0379\pm0.0005$ & $0.0777\pm0.0439$ & $0.0420\pm0.0091$ & 11/12 \\
AlphaBench EA & $0.0447\pm0.0048$ & $0.0333\pm0.0286$ & $0.0441\pm0.0018$ & $0.0791\pm0.0391$ & $0.0448\pm0.0156$ & 12/12 \\
\methodname{} & $0.0364\pm0.0058$ & $0.0213\pm0.0334$ & $0.0356\pm0.0005$ & $0.0557\pm0.0244$ & $0.0357\pm0.0160$ & 11/12 \\
\bottomrule
\end{tabular}%
}

\vspace{2pt}
\begin{tabular}{lrrrrrr}
\toprule
\multicolumn{7}{c}{\textit{B. Managed record evidence}} \\
\midrule
Method & Runs & Unique & Calls/run & Lifecycle & Trace & Record \\
\midrule
Fixed seed-pool & 1 & 1 & 42.0 & 1/0/0 & no & no \\
Random templates & 10 & 4 & $81.9\pm3.9$ & 0/10/0 & no & no \\
Native typed GP & 10 & 10 & $119.6\pm0.8$ & 5/5/0 & no & no \\
AlphaBench EA & 10 & 10 & $120.0\pm0.0$ & 3/7/0 & no & no \\
\methodname{} & 10 & 10 & $94.7\pm10.6$ & 3/7/0 & 10/10 & 10/10 \\
\bottomrule
\end{tabular}
\end{table}

\begin{figure}[t]
    \centering
    \includegraphics[width=0.97\textwidth]{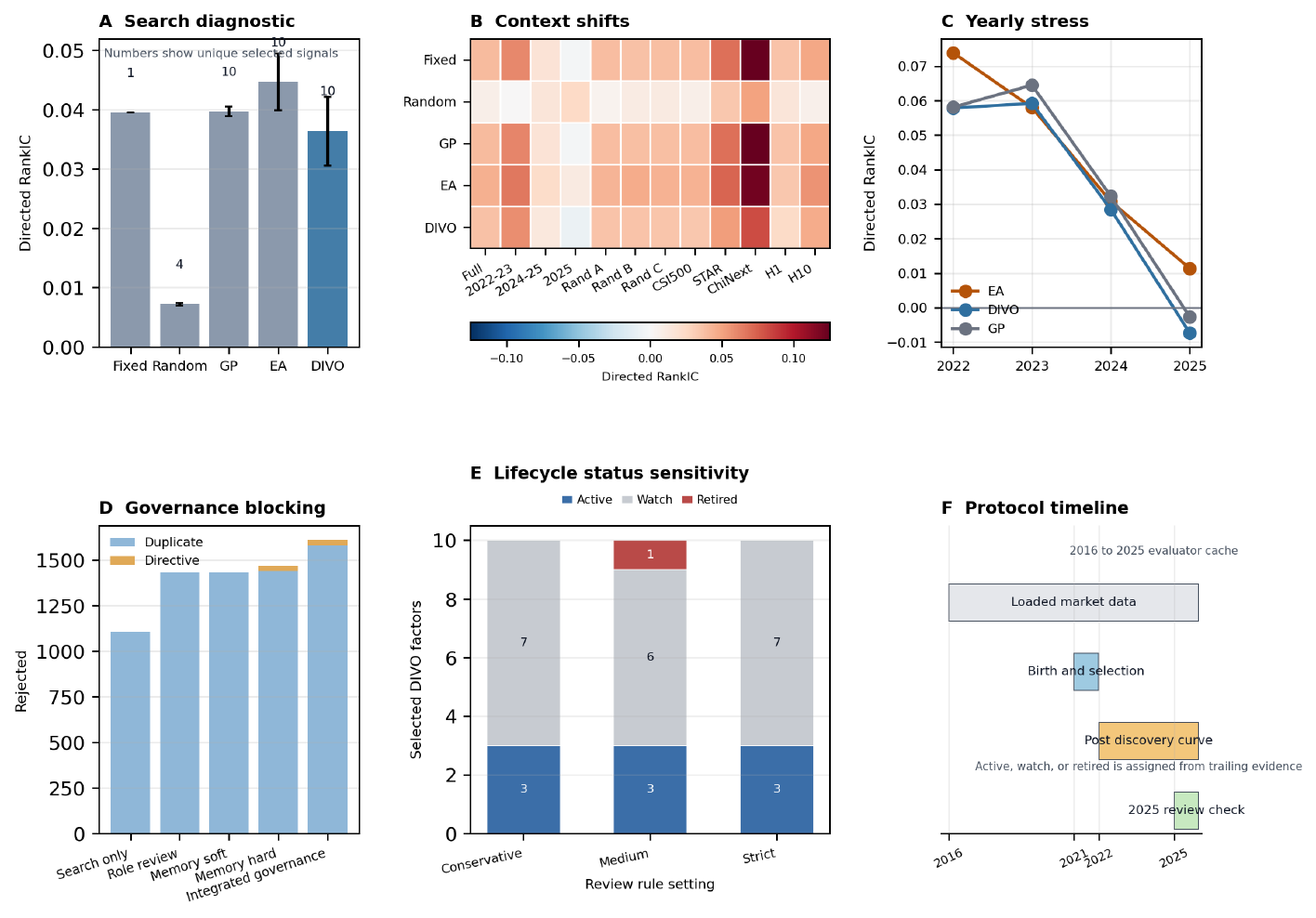}
    \caption{Visual summary of the main experimental evidence. The panels show factor diagnostics, context re-evaluation, yearly stress, governance blocking, lifecycle status sensitivity, and the protocol timeline used for birth context and post discovery review.}
    \label{fig:experiment_dashboard}
\end{figure}

Figure~\ref{fig:experiment_dashboard} summarizes these findings.
Panel A makes the factor-quality boundary visible, and Panel B shows that \methodname{} stays positive in most shifted contexts but weakens under some settings.
Panels D to F show the operational consequence because the runtime blocks duplicate or directive violating candidates, exposes lifecycle sensitivity, separates factor birth from post discovery review, and helps platform operators explain why review is needed after market context changes.
These panels are important for governance because the decision to keep using a mined factor depends on the evidence trail around the score together with the score observed at selection time.

\subsection{Context Re-evaluation and Lifecycle Signals}

The expanded re-evaluation keeps \methodname{} positive in 11 of 12 contexts.
The same context families are applied to every method in Table~\ref{tab:search_effectiveness}, where the comparison methods remain positive in 11 or 12 contexts.
The random stock-pool mean is \(0.0356\pm0.0005\), the external stock-pool mean over China Securities Index 500 (CSI500), STAR Market 300 (STAR300), and ChiNext 300 (ChiNext300) is \(0.0557\pm0.0244\), and the horizon-shift mean is \(0.0357\pm0.0160\).
The 2025 stress window weakens to \(-0.0073\pm0.0135\), which is visible in Figure~\ref{fig:experiment_dashboard}C.
For a factor library manager, this pattern supports a bounded reuse decision.
A factor that is positive across many shifted contexts but weak in a later window can be routed to targeted revalidation under the affected time window, universe, or horizon.
The post discovery curve therefore helps distinguish broad degradation from period-specific weakness and connects the next action to retention, additional testing, or suspension.

\begin{figure}[t]
    \centering
    \includegraphics[width=0.88\textwidth]{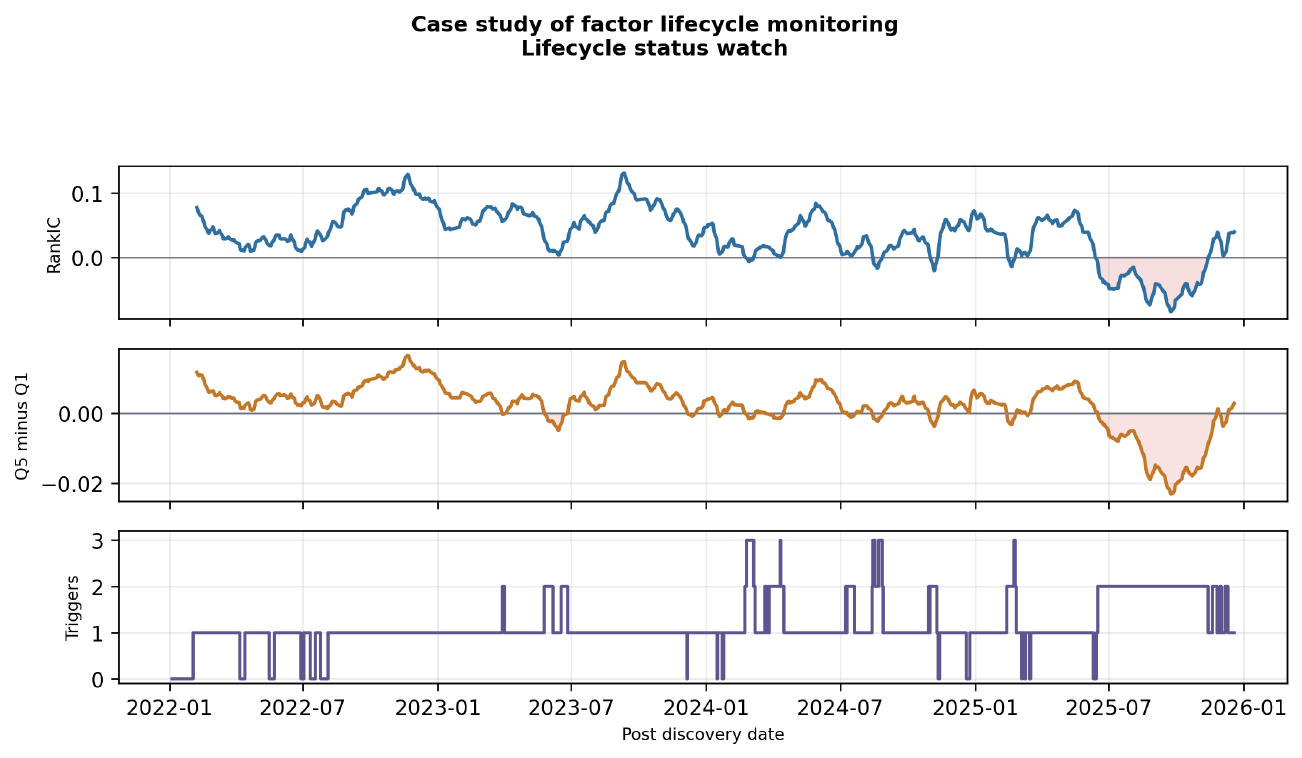}
    \caption{Case study of post discovery lifecycle monitoring. The panels show rolling directed \rankic{}, directed quantile spread, and review triggers after the 2021 birth context.}
    \label{fig:lifecycle_case}
\end{figure}

Figure~\ref{fig:lifecycle_case} illustrates this management role for one selected \methodname{} factor.
The long-window evidence remains positive, yet the trailing curve shows intermittent degradation in \rankic{}, quantile spread, and monotonicity.
The lifecycle label therefore acts as review triage and records why a factor should be watched or revalidated without treating the label as an automatic trading signal.
This matters when a team must decide whether to keep, retest, or suspend a mined factor using visible rolling diagnostics.
The case also separates lifecycle evidence for a mined candidate from ordinary production monitoring for a factor already accepted into a strategy.

\subsection{Governance Ablation}

\begin{table}[H]
\centering
\caption{\methodname{} governance behavior under the 10 seed China Securities Index 300 (CSI300) protocol.}
\label{tab:divo_ablation}
\scriptsize
\resizebox{\textwidth}{!}{%
\begin{tabular}{lrrrrrrrrr}
\toprule
Variant & Runs & Calls/run & Accepted/Rejected & Duplicate block & Directive block & Memory/run & Events/run & Unique & Test dir. \rankic{} \\
\midrule
Search only & 10 & $104.7\pm11.2$ & 1012/1726 & 1105 & 0 & $0.0\pm0.0$ & $1783.4\pm87.3$ & 10 & $0.0336\pm0.0073$ \\
Role review & 10 & $98.8\pm13.5$ & 953/1876 & 1433 & 0 & $0.0\pm0.0$ & $1723.4\pm119.6$ & 10 & $0.0340\pm0.0074$ \\
Memory soft & 10 & $98.8\pm13.5$ & 953/1876 & 1433 & 0 & $122.2\pm11.6$ & $2090.0\pm136.9$ & 10 & $0.0340\pm0.0074$ \\
Memory hard & 10 & $96.4\pm14.0$ & 950/1890 & 1437 & 30 & $123.0\pm9.9$ & $2074.9\pm139.5$ & 10 & $0.0340\pm0.0074$ \\
Integrated governance & 10 & $94.7\pm10.6$ & 934/1932 & 1578 & 30 & $124.4\pm7.0$ & $2034.4\pm111.8$ & 10 & $0.0364\pm0.0058$ \\
\bottomrule
\end{tabular}%
}
\end{table}

\begin{figure}[H]
    \centering
    \includegraphics[width=0.88\textwidth]{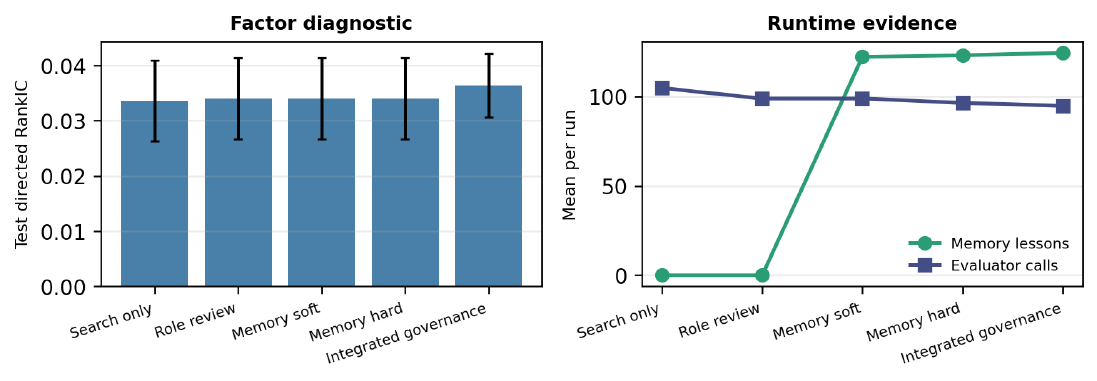}
    \caption{Ablation of governed runtime variants. The left panel reports final factor diagnostics, and the right panel reports memory and evaluator-call evidence produced by each variant.}
    \label{fig:ablation_governance}
\end{figure}

Table~\ref{tab:divo_ablation} and Figure~\ref{fig:ablation_governance} separate factor diagnostics from runtime behavior.
The integrated governance variant rejects 1578 duplicate fingerprints and 30 directive violating candidates before evaluation, records \(124.4\pm7.0\) memory lessons per run, and obtains \(0.0364\pm0.0058\) directed test \rankic{}.
Relative to Search only, Integrated governance makes about 9.6\% fewer evaluator calls and records about 14.1\% more runtime events per run.
The ablation should be read as a runtime accountability test.
It shows how duplicate filtering controls repeated evaluator use, how directive blocking records why a candidate was stopped, and how memory evidence exposes what later runs inherit.
This gives system owners a way to audit autonomous search behavior when the final factor score changes little.
The governed variants make repeated formulas and inherited preferences observable, which supports debugging, cost control, and compliance review.

\FloatBarrier

\subsection{Managed Record Coverage}

\begin{table}[ht]
\centering
\caption{Governance and lifecycle evidence coverage for selected \methodname{} factors.}
\label{tab:contract_coverage}
\scriptsize
\resizebox{\textwidth}{!}{%
\begin{tabular}{lll}
\toprule
Check & Result & Evidence \\
\midrule
Trace evidence & 10/10 & Formula, fingerprint, action, evaluator, and memory evidence \\
Lifecycle construction & 10/10 & Birth profile, curve, evidence log, and status fields constructable \\
Status sensitivity & 0 to 9 active & Watch range 1 to 10 and retired range 0 to 1 \\
2025 gating & -0.0073 to 0.0097 & Always on versus active only directed \rankic{} \\
Top candidate expansion & 30 & 10 active and 20 watch cases \\
\bottomrule
\end{tabular}%
}
\end{table}

Table~\ref{tab:contract_coverage} shows that all ten selected \methodname{} factors retain complete provenance and lifecycle records.
Sensitivity over 81 threshold settings maps the policy range from 0 to 9 active factors, 1 to 10 watch factors, and 0 to 1 retired factors, which supports calibration to review cost and risk tolerance.
The resulting managed record gives researchers a common object for comparing candidates, explaining review triggers, and revisiting a factor when the stock pool or evaluation period changes.

The local model checks evaluate 23 Qwen formulas with 12 audit entries and 14 Gemma formulas with 8 audit entries.
These checks show that the same record contract can wrap controlled local endpoints while preserving the evidence schema.

\FloatBarrier

\section{Discussion}
\label{sec:discussion}

\methodname{} complements factor score optimization with lifecycle-aware evidence that supports reuse, retesting, suspension, and retirement decisions.
Its factor-specific schema organizes birth context, evaluation evidence, post discovery behavior, and semantic audit replay into a managed record that general experiment trackers and machine learning operations platforms can store and orchestrate.
This record gives quantitative researchers and portfolio reviewers a shared basis for inspecting factor origin, applicable context, and later degradation.
Integrated governance also reduces evaluator calls by about 9.6\% while retaining a richer event history for debugging, compliance review, and lifecycle analysis.
Evaluator adapters and calibrated policies extend the management process to additional markets and institutional requirements.

Future work will develop computational reproduction, adaptive lifecycle calibration, general-purpose logging integrations, reviewer decision support, cost-aware portfolio analysis, and broader market evaluation.

\begin{credits}
\subsubsection{\ackname}
This work was supported by the National Natural Science Foundation of China under Grant 62272210.
\end{credits}

\end{document}